\documentclass[aps,prl,reprint,superscriptaddress,nofootinbib,floatfix,longbibliography]{revtex4-2}
\usepackage[T1]{fontenc}
\usepackage{lmodern}
\usepackage[utf8]{inputenc}
\usepackage{amsmath,amssymb,bm}
\usepackage{graphicx,microtype}
\usepackage{hyperref}
\hypersetup{hidelinks,pdftitle={Determining Algebraic Quantum States from a Single Probability},pdfauthor={Tianqi Xiao and Xiaoqi Zhou}}
\AtBeginDocument{\clubpenalty=10000\widowpenalty=10000\brokenpenalty=10000}

\begin{document}
\title{Determining Algebraic Quantum States from a Single Probability}
\author{Tianqi Xiao}
\affiliation{School of Physics and State Key Laboratory of Optoelectronic Materials and Technologies, Sun Yat-sen University, Guangzhou 510275, China}
\author{Xiaoqi Zhou}
\email{zhouxq8@mail.sysu.edu.cn}
\affiliation{School of Physics and State Key Laboratory of Optoelectronic Materials and Technologies, Sun Yat-sen University, Guangzhou 510275, China}
\affiliation{Hefei National Laboratory, University of Science and Technology of China, Hefei 230088, China}

\begin{abstract}
Determining an unrestricted $d$-dimensional quantum state requires at least $d^2-1$ independent measurement probabilities.
Prior structural constraints can reduce this number, yet typically still require multiple probabilities growing with dimension.
In the quantum circuit model, ideal finite circuits of algebraic gates (such as Clifford+$T$) acting on computational-basis inputs, together with partial traces, yield algebraic states---states with algebraic density-matrix entries in a given basis, forming a dense class of arbitrary rank and entanglement.
Here we prove that uniquely determining any algebraic state requires only a single exact probability, obtained from an explicit fixed rank-one projector.
Extending single-projection identification to imperfect state preparation, we establish the exact fidelity threshold for separating any finite set of qubit pure states and derive the projections that globally minimize this threshold for the BB84 four-state alphabet and the six-state alphabet.
We demonstrate their fixed-analyzer readout in a coherent-light polarization experiment, achieving clean label separation for both alphabets.
\end{abstract}
\maketitle

\phantomsection\label{par:I1}
Determining an unknown quantum state from measurement probabilities is a basic problem in quantum information theory \cite{NielsenChuang2010}.
An unrestricted state in a $d$-dimensional Hilbert space has $d^2-1$ independent real parameters, growing as $4^n-1$ for an $n$-qubit system.
Complete reconstruction therefore requires at least $d^2-1$ independent measurement probabilities \cite{James2001}.
Prior structural assumptions, such as purity, low rank, or symmetry, reduce this requirement by restricting the allowed states \cite{Flammia2005,Gross2010,Toth2010,Heinosaari2013}, yet the required number of probabilities is still governed by the remaining continuous degrees of freedom.

\phantomsection\label{par:I2}
In the quantum circuit model, the elementary gate set supplies a qualitatively different prior even when the preparation circuit is unknown.
Any ideal finite circuit of gates with algebraic matrix elements maps a computational-basis input to a state with algebraic density-matrix entries in that basis, which we call an algebraic state; tracing out ancillas or subsystems preserves this property across mixed states of arbitrary rank.
An important example is the universal Clifford+$T$ gate set: finite circuits can approximate arbitrary unitary operations to any desired accuracy \cite{Boykin1999}, while their ideal outputs and reduced states are algebraic \cite{Giles2013}.
Ideal preparation within this circuit model thus supplies an algebraic prior without imposing a bound on circuit depth, rank, or entanglement.

\begin{figure}[t]
\centering
\includegraphics[width=\columnwidth]{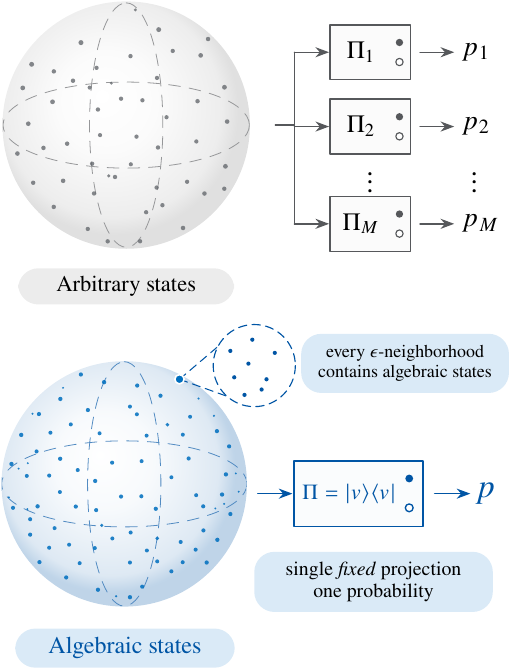}
\caption[Figure 1]{Single-projection determination under an algebraic prior.
Top: an informationally complete set of projection probabilities $p_\ell=\operatorname{Tr}(\Pi_\ell\rho)$ determines an unrestricted state.
Bottom: for $\rho\in\mathcal D_{\mathrm{alg}}(d)$ in a fixed reference basis, the projector $\Pi=|v\rangle\langle v|$ of Eq.~\eqref{eq:2} yields one exact probability $p=\operatorname{Tr}(\Pi\rho)$ that uniquely determines the state.
The inset illustrates density: every trace-distance $\epsilon$-neighborhood of any state contains algebraic states for any $\epsilon>0$.
The dots and Bloch-ball sketches are schematic; the result includes mixed states and holds in any finite dimension.}
\label{fig:1}
\end{figure}

\phantomsection\label{par:I3}
Unlike a low-rank subset or a finite candidate list, algebraic states of arbitrary rank and entanglement form a countably infinite and dense subset of the full finite-dimensional state space (Fig.~\ref{fig:1}, inset).
This set has no freely varying continuous parameters, removing the dimension-counting barrier behind the $d^2-1$ lower bound.
Existing approaches nevertheless use multiple independent probabilities: two measurement bases suffice to uniquely determine an algebraic pure state \cite{Feng2025}, yet their outcome distributions retain up to $2d-2$ independent probabilities\textemdash{}matching the parameter count of an unrestricted pure state---and even single-setting tomography relies on multiple independent outcome probabilities \cite{Stricker2022}.
This leaves open a fundamental question: what is the minimum number of independent probabilities required to uniquely determine an algebraic quantum state of arbitrary rank?

\phantomsection\label{par:I4}
Here we prove that uniquely determining any algebraic quantum state in any finite dimension requires only a single exact probability, obtained from an explicit fixed rank-one projector without restrictions on rank or entanglement.
In a product reference basis, the projector factorizes across subsystems, so even arbitrarily entangled states are determined by the probability of one specified joint outcome of fixed local measurements without entangling operations in the analyzer.
Moving to finite precision, this universal projector yields a strictly positive probability spacing---and hence a nonzero error margin---on every finite algebraic dictionary, such as ideal outputs of bounded-size Clifford+$T$ circuits on a fixed computational-basis input.
When the candidates form a finite set of qubit pure states subject to fidelity-bounded preparation errors, we establish the exact fidelity threshold for single-projection separation and optimize the projection axis to minimize it.
Applying this criterion to the BB84 four-state alphabet and the six-state alphabet, we derive the globally optimal projections and demonstrate fixed-analyzer label separation in a coherent-light polarization experiment.

\phantomsection\label{par:T1}
\vspace{5mm}  
\noindent\textbf{\large Results}\\
\noindent\textbf{ Universal single-projection determination. }  
In a specified reference basis $\{|j\rangle\}_{j=0}^{d-1}$, let $\mathcal D_{\mathrm{alg}}(d)$ denote the states whose density-matrix entries belong to $\overline{\mathbb Q}$, the field of complex algebraic numbers (roots of nonzero polynomials with rational coefficients).
For a fixed binary projective measurement $\{\Pi,I-\Pi\}$ with $\Pi=|v\rangle\langle v|$ and $\langle v|v\rangle=1$, the only independent measurement probability is
\begin{equation}\label{eq:1}
p=\operatorname{Tr}(\Pi\rho)
=\sum_{j,k=0}^{d-1}v_j^*v_k\rho_{jk},
\end{equation}
where $v_j=\langle j|v\rangle$.
The measurement fixes the weights $v_j^*v_k$, whereas the entries $\rho_{jk}$ are unknown but algebraic.
Choosing weights that are linearly independent over $\overline{\mathbb Q}$ prevents distinct algebraic states from yielding the same exact probability; the challenge is to generate all $d^2$ such weights as pairwise products of the $d$ amplitudes of a single normalized vector $|v\rangle$.

\phantomsection\label{par:T2}
This requirement is met by
\begin{equation}\label{eq:2}
|v\rangle=\frac{1}{\sqrt Z}
\sum_{j=0}^{d-1}e^{(1+i)j/d}|j\rangle,
\end{equation}
with normalization factor $Z=\sum_{j=0}^{d-1}e^{2j/d}$.
For the resulting projector $\Pi=|v\rangle\langle v|$, the exact probability $p=\operatorname{Tr}(\Pi\rho)$ uniquely determines every $\rho\in\mathcal D_{\mathrm{alg}}(d)$ (Fig.~\ref{fig:1}).
Suppose that two algebraic states $\rho$ and $\sigma$ yield the same probability, and set $X=\rho-\sigma$.
Substituting Eq.~\eqref{eq:2} and removing the nonzero factor $Z$ gives
\begin{equation}\label{eq:3}
\begin{gathered}
0=Z\langle v|X|v\rangle
=\sum_{j,k=0}^{d-1}X_{jk}e^{\alpha_{jk}},\\
\alpha_{jk}=\frac{j+k+i(k-j)}{d}.
\end{gathered}
\end{equation}
All coefficients $X_{jk}$ and exponents $\alpha_{jk}$ are algebraic.
Because the real and imaginary parts of $\alpha_{jk}$ fix $j+k$ and $k-j$, respectively, equality of two exponents implies equality of both indices, so all $d^2$ exponents are pairwise distinct.
By the Lindemann--Weierstrass theorem, the numbers $e^{\alpha_{jk}}$ are linearly independent over $\overline{\mathbb Q}$ \cite{Baker1975}, forcing every $X_{jk}=0$ and hence $\rho=\sigma$.
The proof holds in any finite dimension and at any rank without requiring $Z$ to be algebraic.
Almost every rank-one or product projector separates this countable class; Eq.~\eqref{eq:2} provides an explicit construction (Supplemental Material~\cite{SupplementalMaterial}, Sec.~S2).

\phantomsection\label{par:T3}
The same exponential amplitudes factorize in any multipartite tensor-product reference basis.
For an $n$-qubit system, expanding the basis index $j$ in binary splits $|v\rangle$ into normalized local states $|v_\ell\rangle$, giving $|v\rangle=\bigotimes_{\ell=1}^{n}|v_\ell\rangle$ and hence
\begin{equation}\label{eq:4}
\Pi=|v\rangle\langle v|
=\bigotimes_{\ell=1}^{n}|v_\ell\rangle\langle v_\ell|.
\end{equation}
When each qubit is measured in a fixed orthonormal basis containing $|v_\ell\rangle$, the event in which all specified local outcomes occur in the same trial has probability $p=\operatorname{Tr}(\Pi\rho)$, while grouping all remaining $2^n-1$ outcome strings yields the complementary effect $I-\Pi$.
This holds even for entangled states $\rho$---whose joint probability $p$ generally differs from the product of local marginals---yet requires no entangling operations in the analyzer.
Finite algebraic-gate circuits with computational-basis ancillas and readout generate only algebraic measurement effects.
Such effects require at least $d^2-1$ independent probabilities to determine every state in $\mathcal D_{\mathrm{alg}}(d)$ (Supplemental Material, Sec.~S2).
Exact realization of Eq.~\eqref{eq:4} therefore uses ideal continuous local rotations rather than finite Clifford+$T$ synthesis (Supplemental Material, Sec.~S3, which also gives local factors for arbitrary composite dimensions).

\begin{figure}[tbp]
\centering
\includegraphics[width=\columnwidth]{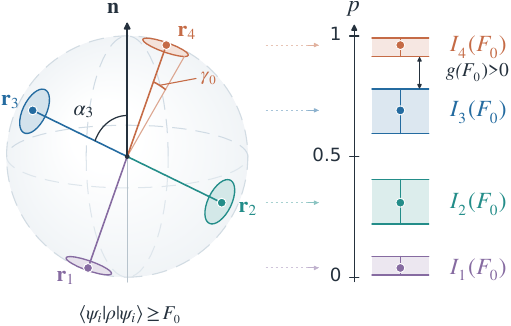}
\caption[Figure 2]{Robust label identification for a finite qubit alphabet.
For candidate $i$, states satisfying $F_i=\langle\psi_i|\rho|\psi_i\rangle\ge F_0$ map under a fixed projection to $\mathcal I_i(F_0)$ in Eq.~\eqref{eq:6}.
Points mark nominal probabilities; bands show the full allowed intervals, including mixed states.
Spherical contours indicate pure-state boundaries, with $\alpha_i=\arccos(\mathbf n\cdot\mathbf r_i)$ and $\gamma_0=2\arccos\sqrt{F_0}$.
The arrow marks one gap; $g(F_0)$ is the smallest neighboring gap.
Exact-probability identification requires $g(F_0)>0$; a readout error bounded by $\epsilon_p$ is accommodated when $g(F_0)>2\epsilon_p$.}
\label{fig:2}
\end{figure}

\phantomsection\label{par:T4}
\vspace{5mm}
\noindent\textbf{Finite-precision regime and alphabet optimization.}
Exact injectivity over the dense class $\mathcal D_{\mathrm{alg}}(d)$ does not imply uniform inverse stability: for $d\ge2$, almost orthogonal algebraic states can yield arbitrarily close projection probabilities (Supplemental Material, Sec.~S4).
Practical preparation settings---such as bounded-size circuits over a finite algebraic gate set on a fixed computational-basis input, or a finite encoding alphabet of algebraic states---instead confine the ideal candidates to a finite dictionary $\mathcal C=\{\rho_i^{(0)}\}_{i=1}^{N}\subset\mathcal D_{\mathrm{alg}}(d)$ ($N\ge2$).
On any such dictionary, injectivity ensures a strictly positive minimum probability spacing,
\begin{equation}\label{eq:5}
\begin{gathered}
\Delta_{\mathcal C}
=\min_{i\ne j}|p_i^{(0)}-p_j^{(0)}|>0,\\
p_i^{(0)}=\operatorname{Tr}(\Pi\rho_i^{(0)}).
\end{gathered}
\end{equation}
If combined preparation, analyzer, and estimation errors shift the measured probability by less than $\Delta_{\mathcal C}/2$ from its nominal value, nearest-probability decoding identifies the label even when noise perturbs the prepared state outside $\mathcal D_{\mathrm{alg}}(d)$.
The universal projector of Eq.~\eqref{eq:2} can therefore be chosen independently of $\mathcal C$, with dictionary-dependent nominal probabilities used for decoding (Supplemental Material, Sec.~S5), though its spacing on a given dictionary can be small.
When $\mathcal C$ is a known pure-state alphabet, where injectivity outside $\mathcal C$ is unnecessary, we optimize the projection axis directly to minimize the critical preparation fidelity for label separation, rather than merely maximize $\Delta_{\mathcal C}$.

\begin{figure}[tbp]
\centering
\includegraphics[width=0.82\columnwidth]{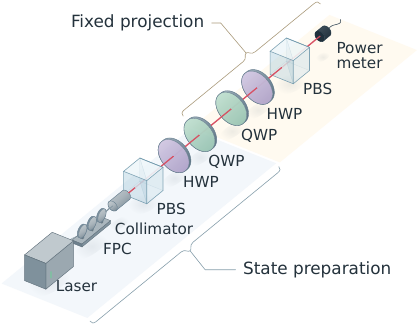}
\caption[Figure 3]{Polarization setup for fixed-analyzer readout.
A 1550-nm continuous-wave laser, fiber polarization controller (FPC), fiber collimator, and input polarizing beam splitter (PBS) supply horizontally polarized light.
A half-wave plate (HWP) followed by a quarter-wave plate (QWP) prepares the polarization state.
The QWP--HWP--PBS analyzer projects onto the transmitted H port, where a power meter records the optical power.
Each alphabet uses its own optimized analyzer settings, held fixed throughout data acquisition.}
\label{fig:3}
\end{figure}

\phantomsection\label{par:T5}
To quantify this preparation-error tolerance, consider a known alphabet $\mathcal C=\{\rho_i^{(0)}=|\psi_i\rangle\langle\psi_i|\}_{i=1}^{N}$ of $N\ge2$ distinct qubit pure states.
Using squared fidelity, we allow arbitrary preparation errors satisfying $F_i=\langle\psi_i|\rho|\psi_i\rangle\ge F_0$ ($0\le F_0\le1$), including mixed prepared states.
Let $\mathbf r_i$ be the target unit Bloch vector and write the fixed rank-one projector as $P_{\mathbf n}=(I+\mathbf n\cdot\boldsymbol\sigma)/2$ with $|\mathbf n|=1$.
With polar angle $\alpha_i=\arccos(\mathbf n\cdot\mathbf r_i)$ and pure-state fidelity-cap angular radius $\gamma_0=2\arccos\sqrt{F_0}$, the allowed probabilities form the tight interval $\mathcal I_i(F_0)=[p_i^-(F_0),p_i^+(F_0)]$ (Fig.~\ref{fig:2}), where
\begin{equation}\label{eq:6}
\begin{aligned}
p_i^-(F_0)&=\cos^2\!\left[\frac{\min(\pi,\alpha_i+\gamma_0)}{2}\right],\\
p_i^+(F_0)&=\cos^2\!\left[\frac{\max(0,\alpha_i-\gamma_0)}{2}\right].
\end{aligned}
\end{equation}
Both endpoints are attained by pure states; Eq.~\eqref{eq:6} specializes the projector fidelity--expectation bounds of Weber \emph{et al.}~\cite{Weber2022} to pure qubit targets, which we use here to optimize one common analyzer across the entire alphabet.
Writing $\Delta_\alpha(\mathbf n)=\min_{i\ne j}|\alpha_i-\alpha_j|$, the intervals $\mathcal I_i(F_0)$ are pairwise disjoint if and only if
\begin{equation}\label{eq:7}
\begin{aligned}
F_0&>F_{\mathrm{crit}}(\mathbf n),\\
F_{\mathrm{crit}}(\mathbf n)&=\cos^2\!\left[\frac{\Delta_\alpha(\mathbf n)}{4}\right].
\end{aligned}
\end{equation}
Maximizing tolerance to arbitrary preparation-error directions is thus equivalent to maximizing $\Delta_\alpha(\mathbf n)$ over unit vectors $\mathbf n$.
For $F_0>F_{\mathrm{crit}}(\mathbf n)$, ordering the candidates by increasing nominal probability defines the minimum neighboring gap $g(F_0)=\min_i[p_{i+1}^-(F_0)-p_i^+(F_0)]>0$; under a total probability-readout error bounded by $\epsilon_p$, the gap-midpoint decision rule succeeds whenever $g(F_0)>2\epsilon_p$ (Supplemental Material, Secs.~S6, S7, and S9).

\begin{figure*}[t]
\centering
\includegraphics[width=0.93\textwidth]{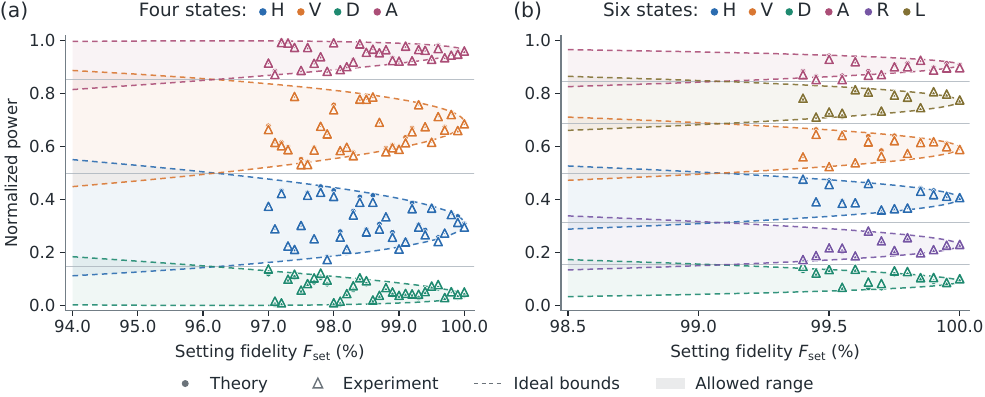}
\caption[Figure 4]{Fixed-projection readout for (a) the four-state and (b) the six-state alphabets [Eq.~\eqref{eq:8}].
Filled circles and open triangles denote model probabilities $p$ and measured normalized H-port powers $\widehat p$ for the same wave-plate angles; colors identify target labels.
Dashed curves and shading show analytical fixed-$F_{\mathrm{set}}$ extrema and allowed ranges, distinct from the cumulative $F_i\ge F_0$ neighborhoods in Fig.~\ref{fig:2}.
Horizontal gray lines mark the model-derived contact boundaries (Supplemental Material, Sec.~S9).
Each four-state (six-state) target comprises 31 (13) settings across $F_{\mathrm{set}}\in[97\%,100\%]$ ($[99.4\%,100\%]$), with theory curves shown down to $94\%$ ($98.5\%$).
Here $F_{\mathrm{set}}$ is calculated from the ideal wave-plate angles, and all tested settings lie above the corresponding critical fidelity.}
\label{fig:4}
\end{figure*}

\phantomsection\label{par:T6}
We apply this criterion to the BB84 four-state alphabet \cite{Bennett2014} and the six-state alphabet \cite{Bruss1998} used in quantum key distribution (QKD).
In polarization encoding, these are $\mathcal C_4=\{|H\rangle,|V\rangle,|D\rangle,|A\rangle\}$ and $\mathcal C_6=\mathcal C_4\cup\{|R\rangle,|L\rangle\}$, with phase convention
\begin{equation}\label{eq:8}
\begin{aligned}
|D\rangle&=\frac{|H\rangle+|V\rangle}{\sqrt2},&
|A\rangle&=\frac{|H\rangle-|V\rangle}{\sqrt2},\\
|R\rangle&=\frac{|H\rangle+i|V\rangle}{\sqrt2},&
|L\rangle&=\frac{|H\rangle-i|V\rangle}{\sqrt2}.
\end{aligned}
\end{equation}
The two alphabets comprise two and three mutually unbiased bases, respectively, and all candidate states are algebraic in the $\{|H\rangle,|V\rangle\}$ basis.
Applied directly in this basis for $d=2$, the explicit universal projector of Eq.~\eqref{eq:2} already separates both alphabets, but requires $F_0>0.989454$ on $\mathcal C_4$ and $F_0>0.999894$ on $\mathcal C_6$.
Maximizing $\Delta_\alpha(\mathbf n)$ instead equalizes adjacent polar-angle spacings at $\Delta_\alpha=\pi/4$ for $\mathcal C_4$ and $\Delta_\alpha=m_*$ for $\mathcal C_6$, yielding globally optimal fixed rank-one projections with critical fidelities
\begin{equation}\label{eq:9}
\begin{aligned}
F_{\mathrm{crit}}^{(4)}
&=\cos^2\frac{\pi}{16}\simeq0.961940,\\
F_{\mathrm{crit}}^{(6)}
&=\cos^2\frac{m_*}{4}\simeq0.990863,
\end{aligned}
\end{equation}
where $m_*\in(0,\pi/5)$ solves $\cos m_*+\cos3m_*+\cos5m_*=1$.
Relative to Eq.~\eqref{eq:2} in the $\{|H\rangle,|V\rangle\}$ basis, these optimized axes enlarge the tolerable preparation infidelity $1-F_{\mathrm{crit}}$ by factors of approximately $3.6$ and $86$, respectively (see Supplemental Material, Sec.~S8, for the optimal axes and global optimality proofs).

\phantomsection\label{par:E1}
\vspace{5mm}
\noindent\textbf{Polarization experiment.}
We demonstrate fixed-analyzer readout of the optimized four- and six-state projections in a 1550-nm coherent-light polarization experiment (Fig.~\ref{fig:3}).
Horizontally polarized light from a continuous-wave laser passes through a half-wave plate (HWP) and a quarter-wave plate (QWP) for state preparation, followed by a QWP--HWP--PBS analyzer (with PBS denoting a polarizing beam splitter) projecting onto the transmitted H port.
Within each alphabet's data set, the analyzer remains fixed while the preparation wave plates sample model states at prescribed fidelities.
For an ideal lossless analyzer, the normalized polarization coherence matrix $\rho_{\mathrm{pol}}$ yields the transmitted H-port power fraction $p=\operatorname{Tr}(P_{\mathbf n}\rho_{\mathrm{pol}})$.
This fixed-analyzer readout is directly applicable to polarization-encoded transmitters \cite{Avesani2021}, whether for repeated-setting label identification or label-conditioned consistency checks without active basis switching (Supplemental Material, Sec.~S9).
We normalize the measured H-port power as $\widehat p=W/W_{\mathrm{ref}}$, using a single full-scale reference $W_{\mathrm{ref}}$---recorded by aligning a prepared polarization state with the analyzer projection---shared across both data sets without any fitted scale or offset (Supplemental Material, Secs.~S10 and S11).

\phantomsection\label{par:E2}
For the four-state alphabet [Fig.~\ref{fig:4}(a)], we test 31 preparation settings per target from $F_{\mathrm{set}}=1$ down to $0.970$ in steps of $0.001$, where $F_{\mathrm{set}}$ is the nominal fidelity prescribed by the ideal wave-plate model.
At each $F_{\mathrm{set}}<1$, one azimuthal deviation direction on the Bloch sphere is sampled uniformly on the corresponding constant-fidelity circle.
Across all 124 settings, the measured normalized powers exhibit a mean absolute deviation of $9.34\times10^{-3}$ from the ideal model predictions, and the four sampled label ranges remain clearly separated with a minimum gap of $0.0352$ (between $D$ and $H$).

\phantomsection\label{par:E3}
For the six-state alphabet [Fig.~\ref{fig:4}(b)], an analogous scan tests 13 preparation settings per target from $F_{\mathrm{set}}=1$ down to $0.994$ in steps of $0.0005$ (78 settings in total), yielding a mean absolute deviation of $8.58\times10^{-3}$ and a minimum separation of $0.0255$ among the six sampled label ranges (between $D$ and $R$).
Some measured powers fall outside the ideal fixed-$F_{\mathrm{set}}$ envelopes, indicating departures from the ideal preparation-and-readout model.
All 124 four-state and 78 six-state normalized-power readouts nevertheless lie on the correct sides of the analytical contact boundaries, which are fixed by the model without fitting to the data (gray lines in Fig.~\ref{fig:4}; Supplemental Material, Sec.~S9).
Every tested preparation setting is thus assigned to its prepared label, demonstrating clean fixed-analyzer separation for both alphabets.

\phantomsection\label{par:D1}
\vspace{5mm}  
\noindent\textbf{\large{Discussion}}\\
\noindent In summary, we have proved that uniquely determining any finite-dimensional algebraic quantum state requires only a single exact probability, obtained from an explicit, locally factorizable rank-one projector.
This holds at arbitrary rank and entanglement, covering all ideal outputs and reduced states of finite Clifford+$T$ circuits from computational-basis inputs, and yields a strictly positive error margin on every finite algebraic dictionary.
Within the same fixed binary readout architecture, we established the exact fidelity threshold for separating any finite set of qubit pure states, derived the globally optimal projections for the BB84 four-state alphabet and the six-state alphabet, and demonstrated clean fixed-analyzer label separation in a coherent-light polarization experiment.

\phantomsection\label{par:D2}
More broadly, our results show that pairing the countable arithmetic structure of algebraic states with transcendental projection weights bypasses continuous manifold-dimension bounds, injectively mapping a dense class of mixed and entangled states into a single probability coordinate.
For discrete signal alphabets, such static single-analyzer projections support label-conditioned consistency checks without active basis switching and extend naturally to multiqubit and higher-dimensional encodings.
An open theoretical challenge is to establish sharp lower bounds on the probability spacing $\Delta_{\mathcal C}$ as a function of gate count or $T$-count for Clifford+$T$ circuits on a fixed initialized register, directly linking transcendental number theory to the sample complexity of identifying their output states.

\vspace{5mm}  
\noindent\textbf{\large Data availability}\\
\noindent The data that support this study are available from the corresponding author upon reasonable request.

\noindent\textbf{\large Acknowledgments}\\
\noindent This work was supported by the National Natural Science Foundation of China (Grant No. 62575313) and Guangzhou Science and Technology Program (2024A04J6541).
X. Zhou acknowledges support from the Quantum Science and Technology-National Science and Technology Major Project (Grant No. 2021ZD0300702).

\noindent\textbf{\large Author contributions}\\
\noindent T. X. and X. Z. initiated this work. T. X. proved the main theorem. X. Z. developed the readout scheme for finite alphabets, designed the experiment, and supervised the project. T. X. performed the experiment. X. Z. and T. X. wrote the manuscript.


\begin{thebibliography}{16}%
\makeatletter
\providecommand \@ifxundefined [1]{%
 \@ifx{#1\undefined}
}%
\providecommand \@ifnum [1]{%
 \ifnum #1\expandafter \@firstoftwo
 \else \expandafter \@secondoftwo
 \fi
}%
\providecommand \@ifx [1]{%
 \ifx #1\expandafter \@firstoftwo
 \else \expandafter \@secondoftwo
 \fi
}%
\providecommand \natexlab [1]{#1}%
\providecommand \enquote  [1]{``#1''}%
\providecommand \bibnamefont  [1]{#1}%
\providecommand \bibfnamefont [1]{#1}%
\providecommand \citenamefont [1]{#1}%
\providecommand \href@noop [0]{\@secondoftwo}%
\providecommand \href [0]{\begingroup \@sanitize@url \@href}%
\providecommand \@href[1]{\@@startlink{#1}\@@href}%
\providecommand \@@href[1]{\endgroup#1\@@endlink}%
\providecommand \@sanitize@url [0]{\catcode `\\12\catcode `\$12\catcode `\&12\catcode `\#12\catcode `\^12\catcode `\_12\catcode `\%12\relax}%
\providecommand \@@startlink[1]{}%
\providecommand \@@endlink[0]{}%
\providecommand \url  [0]{\begingroup\@sanitize@url \@url }%
\providecommand \@url [1]{\endgroup\@href {#1}{\urlprefix }}%
\providecommand \urlprefix  [0]{URL }%
\providecommand \Eprint [0]{\href }%
\providecommand \doibase [0]{https://doi.org/}%
\providecommand \selectlanguage [0]{\@gobble}%
\providecommand \bibinfo  [0]{\@secondoftwo}%
\providecommand \bibfield  [0]{\@secondoftwo}%
\providecommand \translation [1]{[#1]}%
\providecommand \BibitemOpen [0]{}%
\providecommand \bibitemStop [0]{}%
\providecommand \bibitemNoStop [0]{.\EOS\space}%
\providecommand \EOS [0]{\spacefactor3000\relax}%
\providecommand \BibitemShut  [1]{\csname bibitem#1\endcsname}%
\let\auto@bib@innerbib\@empty
\bibitem [{\citenamefont {Nielsen}\ and\ \citenamefont {Chuang}(2010)}]{NielsenChuang2010}%
  \BibitemOpen
  \bibfield  {author} {\bibinfo {author} {\bibfnamefont {M.~A.}\ \bibnamefont {Nielsen}}\ and\ \bibinfo {author} {\bibfnamefont {I.~L.}\ \bibnamefont {Chuang}},\ }\href {https://doi.org/10.1017/CBO9780511976667} {\emph {\bibinfo {title} {Quantum Computation and Quantum Information}}},\ \bibinfo {edition} {10th}\ ed.\ (\bibinfo  {publisher} {Cambridge University Press},\ \bibinfo {address} {Cambridge},\ \bibinfo {year} {2010})\BibitemShut {NoStop}%
\bibitem [{\citenamefont {James}\ \emph {et~al.}(2001)\citenamefont {James}, \citenamefont {Kwiat}, \citenamefont {Munro},\ and\ \citenamefont {White}}]{James2001}%
  \BibitemOpen
  \bibfield  {author} {\bibinfo {author} {\bibfnamefont {D.~F.~V.}\ \bibnamefont {James}}, \bibinfo {author} {\bibfnamefont {P.~G.}\ \bibnamefont {Kwiat}}, \bibinfo {author} {\bibfnamefont {W.~J.}\ \bibnamefont {Munro}},\ and\ \bibinfo {author} {\bibfnamefont {A.~G.}\ \bibnamefont {White}},\ }\bibfield  {title} {\bibinfo {title} {Measurement of qubits},\ }\href {https://doi.org/10.1103/PhysRevA.64.052312} {\bibfield  {journal} {\bibinfo  {journal} {Phys. Rev. A}\ }\textbf {\bibinfo {volume} {64}},\ \bibinfo {pages} {052312} (\bibinfo {year} {2001})}\BibitemShut {NoStop}%
\bibitem [{\citenamefont {Flammia}\ \emph {et~al.}(2005)\citenamefont {Flammia}, \citenamefont {Silberfarb},\ and\ \citenamefont {Caves}}]{Flammia2005}%
  \BibitemOpen
  \bibfield  {author} {\bibinfo {author} {\bibfnamefont {S.~T.}\ \bibnamefont {Flammia}}, \bibinfo {author} {\bibfnamefont {A.}~\bibnamefont {Silberfarb}},\ and\ \bibinfo {author} {\bibfnamefont {C.~M.}\ \bibnamefont {Caves}},\ }\bibfield  {title} {\bibinfo {title} {Minimal informationally complete measurements for pure states},\ }\href {https://doi.org/10.1007/s10701-005-8658-z} {\bibfield  {journal} {\bibinfo  {journal} {Found. Phys.}\ }\textbf {\bibinfo {volume} {35}},\ \bibinfo {pages} {1985} (\bibinfo {year} {2005})}\BibitemShut {NoStop}%
\bibitem [{\citenamefont {Gross}\ \emph {et~al.}(2010)\citenamefont {Gross}, \citenamefont {Liu}, \citenamefont {Flammia}, \citenamefont {Becker},\ and\ \citenamefont {Eisert}}]{Gross2010}%
  \BibitemOpen
  \bibfield  {author} {\bibinfo {author} {\bibfnamefont {D.}~\bibnamefont {Gross}}, \bibinfo {author} {\bibfnamefont {Y.-K.}\ \bibnamefont {Liu}}, \bibinfo {author} {\bibfnamefont {S.~T.}\ \bibnamefont {Flammia}}, \bibinfo {author} {\bibfnamefont {S.}~\bibnamefont {Becker}},\ and\ \bibinfo {author} {\bibfnamefont {J.}~\bibnamefont {Eisert}},\ }\bibfield  {title} {\bibinfo {title} {Quantum state tomography via compressed sensing},\ }\href {https://doi.org/10.1103/PhysRevLett.105.150401} {\bibfield  {journal} {\bibinfo  {journal} {Phys. Rev. Lett.}\ }\textbf {\bibinfo {volume} {105}},\ \bibinfo {pages} {150401} (\bibinfo {year} {2010})}\BibitemShut {NoStop}%
\bibitem [{\citenamefont {T{\'o}th}\ \emph {et~al.}(2010)\citenamefont {T{\'o}th}, \citenamefont {Wieczorek}, \citenamefont {Gross}, \citenamefont {Krischek}, \citenamefont {Schwemmer},\ and\ \citenamefont {Weinfurter}}]{Toth2010}%
  \BibitemOpen
  \bibfield  {author} {\bibinfo {author} {\bibfnamefont {G.}~\bibnamefont {T{\'o}th}}, \bibinfo {author} {\bibfnamefont {W.}~\bibnamefont {Wieczorek}}, \bibinfo {author} {\bibfnamefont {D.}~\bibnamefont {Gross}}, \bibinfo {author} {\bibfnamefont {R.}~\bibnamefont {Krischek}}, \bibinfo {author} {\bibfnamefont {C.}~\bibnamefont {Schwemmer}},\ and\ \bibinfo {author} {\bibfnamefont {H.}~\bibnamefont {Weinfurter}},\ }\bibfield  {title} {\bibinfo {title} {Permutationally invariant quantum tomography},\ }\href {https://doi.org/10.1103/PhysRevLett.105.250403} {\bibfield  {journal} {\bibinfo  {journal} {Phys. Rev. Lett.}\ }\textbf {\bibinfo {volume} {105}},\ \bibinfo {pages} {250403} (\bibinfo {year} {2010})}\BibitemShut {NoStop}%
\bibitem [{\citenamefont {Heinosaari}\ \emph {et~al.}(2013)\citenamefont {Heinosaari}, \citenamefont {Mazzarella},\ and\ \citenamefont {Wolf}}]{Heinosaari2013}%
  \BibitemOpen
  \bibfield  {author} {\bibinfo {author} {\bibfnamefont {T.}~\bibnamefont {Heinosaari}}, \bibinfo {author} {\bibfnamefont {L.}~\bibnamefont {Mazzarella}},\ and\ \bibinfo {author} {\bibfnamefont {M.~M.}\ \bibnamefont {Wolf}},\ }\bibfield  {title} {\bibinfo {title} {Quantum tomography under prior information},\ }\href {https://doi.org/10.1007/s00220-013-1671-8} {\bibfield  {journal} {\bibinfo  {journal} {Commun. Math. Phys.}\ }\textbf {\bibinfo {volume} {318}},\ \bibinfo {pages} {355} (\bibinfo {year} {2013})}\BibitemShut {NoStop}%
\bibitem [{\citenamefont {Boykin}\ \emph {et~al.}(1999)\citenamefont {Boykin}, \citenamefont {Mor}, \citenamefont {Pulver}, \citenamefont {Roychowdhury},\ and\ \citenamefont {Vatan}}]{Boykin1999}%
  \BibitemOpen
  \bibfield  {author} {\bibinfo {author} {\bibfnamefont {P.~O.}\ \bibnamefont {Boykin}}, \bibinfo {author} {\bibfnamefont {T.}~\bibnamefont {Mor}}, \bibinfo {author} {\bibfnamefont {M.}~\bibnamefont {Pulver}}, \bibinfo {author} {\bibfnamefont {V.}~\bibnamefont {Roychowdhury}},\ and\ \bibinfo {author} {\bibfnamefont {F.}~\bibnamefont {Vatan}},\ }\href {https://doi.org/10.48550/arXiv.quant-ph/9906054} {\bibinfo {title} {On universal and fault-tolerant quantum computing}} (\bibinfo {year} {1999}),\ \Eprint {https://arxiv.org/abs/quant-ph/9906054} {arXiv:quant-ph/9906054} \BibitemShut {NoStop}%
\bibitem [{\citenamefont {Giles}\ and\ \citenamefont {Selinger}(2013)}]{Giles2013}%
  \BibitemOpen
  \bibfield  {author} {\bibinfo {author} {\bibfnamefont {B.}~\bibnamefont {Giles}}\ and\ \bibinfo {author} {\bibfnamefont {P.}~\bibnamefont {Selinger}},\ }\bibfield  {title} {\bibinfo {title} {Exact synthesis of multiqubit {Clifford+T} circuits},\ }\href {https://doi.org/10.1103/PhysRevA.87.032332} {\bibfield  {journal} {\bibinfo  {journal} {Phys. Rev. A}\ }\textbf {\bibinfo {volume} {87}},\ \bibinfo {pages} {032332} (\bibinfo {year} {2013})}\BibitemShut {NoStop}%
\bibitem [{\citenamefont {Feng}\ \emph {et~al.}(2025)\citenamefont {Feng} \emph {et~al.}}]{Feng2025}%
  \BibitemOpen
  \bibfield  {author} {\bibinfo {author} {\bibfnamefont {T.}~\bibnamefont {Feng}} \emph {et~al.},\ }\href {https://doi.org/10.48550/arXiv.2501.17061} {\bibinfo {title} {Two measurement bases are asymptotically informationally complete for any pure state tomography}} (\bibinfo {year} {2025}),\ \Eprint {https://arxiv.org/abs/2501.17061} {arXiv:2501.17061 [quant-ph]} \BibitemShut {NoStop}%
\bibitem [{\citenamefont {Stricker}\ \emph {et~al.}(2022)\citenamefont {Stricker} \emph {et~al.}}]{Stricker2022}%
  \BibitemOpen
  \bibfield  {author} {\bibinfo {author} {\bibfnamefont {R.}~\bibnamefont {Stricker}} \emph {et~al.},\ }\bibfield  {title} {\bibinfo {title} {Experimental single-setting quantum state tomography},\ }\href {https://doi.org/10.1103/PRXQuantum.3.040310} {\bibfield  {journal} {\bibinfo  {journal} {PRX Quantum}\ }\textbf {\bibinfo {volume} {3}},\ \bibinfo {pages} {040310} (\bibinfo {year} {2022})}\BibitemShut {NoStop}%
\bibitem [{\citenamefont {Baker}(1975)}]{Baker1975}%
  \BibitemOpen
  \bibfield  {author} {\bibinfo {author} {\bibfnamefont {A.}~\bibnamefont {Baker}},\ }\href {https://doi.org/10.1017/CBO9780511565977} {\emph {\bibinfo {title} {Transcendental Number Theory}}}\ (\bibinfo  {publisher} {Cambridge University Press},\ \bibinfo {address} {Cambridge},\ \bibinfo {year} {1975})\BibitemShut {NoStop}%
\bibitem [{Sup()}]{SupplementalMaterial}%
  \BibitemOpen
  \bibinfo {note} {See Supplemental Material for the algebraic-state class, explicit and generic separation, the algebraic-measurement lower bound, tensor factorization, finite-precision limitations, fidelity intervals, global optimality proofs, and readout-error conditions, recorded-power normalization, and data analysis}\BibitemShut {NoStop}%
\bibitem [{\citenamefont {Weber}\ \emph {et~al.}(2022)\citenamefont {Weber} \emph {et~al.}}]{Weber2022}%
  \BibitemOpen
  \bibfield  {author} {\bibinfo {author} {\bibfnamefont {M.}~\bibnamefont {Weber}} \emph {et~al.},\ }\bibfield  {title} {\bibinfo {title} {Toward reliability in the {NISQ} era: Robust interval guarantee for quantum measurements on approximate states},\ }\href {https://doi.org/10.1103/PhysRevResearch.4.033217} {\bibfield  {journal} {\bibinfo  {journal} {Phys. Rev. Research}\ }\textbf {\bibinfo {volume} {4}},\ \bibinfo {pages} {033217} (\bibinfo {year} {2022})}\BibitemShut {NoStop}%
\bibitem [{\citenamefont {Bennett}\ and\ \citenamefont {Brassard}(2014)}]{Bennett2014}%
  \BibitemOpen
  \bibfield  {author} {\bibinfo {author} {\bibfnamefont {C.~H.}\ \bibnamefont {Bennett}}\ and\ \bibinfo {author} {\bibfnamefont {G.}~\bibnamefont {Brassard}},\ }\bibfield  {title} {\bibinfo {title} {Quantum cryptography: Public key distribution and coin tossing},\ }\href {https://doi.org/10.1016/j.tcs.2014.05.025} {\bibfield  {journal} {\bibinfo  {journal} {Theor. Comput. Sci.}\ }\textbf {\bibinfo {volume} {560}},\ \bibinfo {pages} {7} (\bibinfo {year} {2014})}\BibitemShut {NoStop}%
\bibitem [{\citenamefont {Bru{\ss}}(1998)}]{Bruss1998}%
  \BibitemOpen
  \bibfield  {author} {\bibinfo {author} {\bibfnamefont {D.}~\bibnamefont {Bru{\ss}}},\ }\bibfield  {title} {\bibinfo {title} {Optimal eavesdropping in quantum cryptography with six states},\ }\href {https://doi.org/10.1103/PhysRevLett.81.3018} {\bibfield  {journal} {\bibinfo  {journal} {Phys. Rev. Lett.}\ }\textbf {\bibinfo {volume} {81}},\ \bibinfo {pages} {3018} (\bibinfo {year} {1998})}\BibitemShut {NoStop}%
\bibitem [{\citenamefont {Avesani}\ \emph {et~al.}(2021)\citenamefont {Avesani} \emph {et~al.}}]{Avesani2021}%
  \BibitemOpen
  \bibfield  {author} {\bibinfo {author} {\bibfnamefont {M.}~\bibnamefont {Avesani}} \emph {et~al.},\ }\bibfield  {title} {\bibinfo {title} {Full daylight quantum-key-distribution at 1550 nm enabled by integrated silicon photonics},\ }\href {https://doi.org/10.1038/s41534-021-00421-2} {\bibfield  {journal} {\bibinfo  {journal} {npj Quantum Inf.}\ }\textbf {\bibinfo {volume} {7}},\ \bibinfo {pages} {93} (\bibinfo {year} {2021})}\BibitemShut {NoStop}%
\end{thebibliography}

%

\end{document}


\title{\texorpdfstring{Supplemental Material:\\Determining Algebraic Quantum States from a Single Probability}{Supplemental Material: Determining Algebraic Quantum States from a Single Probability}} \author{Tianqi Xiao} \affiliation{School of Physics and State Key Laboratory of Optoelectronic Materials and Technologies, Sun Yat-sen University, Guangzhou 510275, China} \author{Xiaoqi Zhou} \email{zhouxq8@mail.sysu.edu.cn} \affiliation{School of Physics and State Key Laboratory of Optoelectronic Materials and Technologies, Sun Yat-sen University, Guangzhou 510275, China} \affiliation{Hefei National Laboratory, University of Science and Technology of China, Hefei 230088, China} \maketitle

Sections~\ref{sec:algebraic}--\ref{sec:instability} establish the properties and exact identification of algebraic states; Secs.~\ref{sec:finite}--\ref{sec:readout} develop finite-set tolerance and robust identification; and Secs.~\ref{sec:experiment} and \ref{sec:dataprocess} describe the polarization implementation and experimental summary statistics.

\section{The algebraic-state class: countability, density, and circuit closure} \label{sec:algebraic}

Fix the reference basis in dimension $d$ and let \begin{equation} \mathcal D_{\mathrm{alg}}(d) =\{\rho\succeq0:\Tr\rho=1,\ \rho_{jk}\in\Alg\}. \label{eq:algebraic-class} \end{equation} The complex algebraic numbers form a countable field closed under complex conjugation. Algebraicity refers to the chosen basis and need not survive a general basis transformation. A finite Cartesian product of this field is countable, so $\mathcal D_{\mathrm{alg}}(d)$ is countable and contains no open subset of the continuous state space for $d\ge2$. It can nevertheless be dense.

To prove density while preserving positivity, choose $B_q\in\mathbb Q(i)^{d\times d}$ tending to $\sqrt\rho$. For sufficiently large $q$, $B_q\ne0$, and \begin{equation} \rho_q=\frac{B_qB_q^\dagger}{\Tr(B_qB_q^\dagger)} \label{eq:dense-approximation} \end{equation} is positive and has unit trace and Gaussian-rational entries. Continuity in finite dimension gives $\|\rho_q-\rho\|_1\to0$. Normalizing Gaussian-rational vectors similarly yields a dense set of algebraic pure states, since the normalization square root is algebraic. Algebraic states have no minimum spacing; the inset in main-text Fig.~1 depicts a neighborhood, not a lattice cell.

For rank-one states, the density-matrix definition agrees with the algebraic-amplitude definition up to a global phase. Choose $k$ with $\rho_{kk}>0$ and set $\psi_j=\rho_{jk}/\sqrt{\rho_{kk}}$. The amplitudes are algebraic and normalized, with $\rho=|\psi\rangle\langle\psi|$. Conversely, algebraic amplitudes yield algebraic density-matrix entries. This pure-state class therefore agrees with that in Ref.~\cite{Feng2025}.

Finite circuits of gates with algebraic entries preserve the algebraicity of computational-basis inputs. Forming density matrices and taking partial traces involve only finite sums, products, and conjugations. This includes ideal finite Clifford+$T$ circuits~\cite{Giles2013}, but does not imply that the gate set exactly synthesizes every algebraic state or that arbitrary analog noise preserves algebraicity. Approximate universality and the exact algebraicity of finite ideal circuit outputs are distinct properties.

\section{The explicit construction and generic separation} \label{sec:construction}

The main text uses \begin{equation} |v\rangle=Z^{-1/2}\sum_{j=0}^{d-1}e^{(1+i)j/d}|j\rangle, \qquad Z=\sum_{j=0}^{d-1}e^{2j/d}. \label{eq:universal-projector} \end{equation} For algebraic states with equal probabilities, $X=\rho-\sigma$ obeys \begin{equation} 0=\sum_{j,k}X_{jk}e^{\alpha_{jk}}, \qquad \alpha_{jk}=\frac{j+k+i(k-j)}d. \label{eq:exponential-relation} \end{equation} Equality of two exponents fixes both the sum and difference of their indices, so the $d^2$ exponents are distinct algebraic numbers. Their exponentials are linearly independent over $\Alg$ by the Lindemann--Weierstrass theorem~\cite{Baker1975}, hence $X=0$. Multiplying by the common nonzero $Z$ does not require $Z$ to be algebraic. The proof uses linear independence, not algebraic independence; multiplicative relations among the exponentials do not invalidate it. The case $d=1$ is trivial.

Abstract separation also follows from countability. For each nonzero Hermitian state difference $X$, the function $v\mapsto\langle v|X|v\rangle$ is nontrivial and real analytic on the unit sphere, so its zero set has Haar measure zero. A countable state set has countably many pairs; the union of their collision sets therefore has measure zero. Almost every rank-one projector separates the class. The argument also holds on a product of local unit spheres, since product projectors span the Hermitian operator space and the corresponding function cannot vanish identically for nonzero $X$.

Whereas this measure-zero argument is nonconstructive, Eq.~\eqref{eq:universal-projector} supplies an explicit closed-form projector in every finite dimension together with the direct product realization below.

\textit{Algebraic measurement effects.}---For $d\ge2$, let $\mathbb A=\Alg\cap\mathbb R$ and let $E_1,\ldots,E_m$ be measurement effects with algebraic entries in the reference basis. Choose a traceless Hermitian basis $H_1,\ldots,H_{d^2-1}$ with algebraic entries and define $B_{\ell a}=\Tr(E_\ell H_a)\in\mathbb A$. If $\operatorname{rank}B<d^2-1$, Gaussian elimination over $\mathbb A$ gives a nonzero vector $x\in\mathbb A^{d^2-1}$ with $Bx=0$. Hence $X=\sum_a x_aH_a$ is a nonzero traceless Hermitian algebraic matrix satisfying $\Tr(E_\ell X)=0$ for every $\ell$. For a positive rational $\varepsilon<1/(d\|X\|_{\mathrm{op}})$, the states
\[
\rho_\pm=\frac{I}{d}\pm\varepsilon X
\]
are distinct, full-rank, and algebraic, yet $\Tr(E_\ell\rho_+)=\Tr(E_\ell\rho_-)$ for every $\ell$. Thus algebraic measurement effects are injective on the entire class $\mathcal D_{\mathrm{alg}}(d)$ if and only if they are informationally complete on all density matrices. In particular, at least $d^2-1$ independent probabilities are necessary.

The bound is attainable with algebraic rank-one projectors: use $d-1$ computational-basis projectors and, for each $j<k$, the projectors onto $(|j\rangle+|k\rangle)/\sqrt2$ and $(|j\rangle+i|k\rangle)/\sqrt2$. Their $(d-1)+2\binom d2=d^2-1$ probabilities determine every density-matrix entry.

\section{Tensor factorization and joint readout} \label{sec:factorization}

Consider an $n$-partite system with total Hilbert-space dimension $d=\prod_{\ell=1}^{n}d_\ell$, where $d_\ell$ is the dimension of subsystem $\ell$. Adopt the mixed-radix basis convention \begin{equation} |j\rangle=\bigotimes_{\ell=1}^{n}|j_\ell\rangle, \qquad j=\sum_{\ell=1}^{n}w_\ell j_\ell. \label{eq:mixed-radix} \end{equation} Here $w_1=1$, $w_\ell=\prod_{r<\ell}d_r$, and $0\le j_\ell<d_\ell$. Define \begin{equation} |v_\ell\rangle=Z_\ell^{-1/2}\sum_{a=0}^{d_\ell-1} e^{(1+i)w_\ell a/d}|a\rangle, \qquad Z_\ell=\sum_{a=0}^{d_\ell-1}e^{2w_\ell a/d}. \label{eq:local-factors} \end{equation} Expanding the product yields $Z=\prod_\ell Z_\ell$ and $|v\rangle=\bigotimes_\ell|v_\ell\rangle$. For qubits, $w_\ell=2^{\ell-1}$, and each local factor is proportional to $|0\rangle+e^{(1+i)2^{\ell-1}/2^n}|1\rangle$. The leftmost tensor factor corresponds to the least significant bit. Reversing both the basis ordering and the factors gives an equivalent convention.

Measuring in each local basis and retaining the event in which all specified outcomes occur gives \begin{equation} p=\Tr\!\left[\left(\bigotimes_\ell|v_\ell\rangle\langle v_\ell|\right)\rho\right]. \label{eq:joint-probability} \end{equation} This is a joint probability, generally not the product of local marginals for entangled or classically correlated inputs. Grouping all other local outcome strings gives the complementary binary outcome. The analyzer assumes ideal local rotations, not exact finite Clifford+$T$ synthesis: for $d\ge2$, Eq.~\eqref{eq:universal-projector} gives the transcendental ratio $\Pi_{11}/\Pi_{00}=e^{2/d}$, whereas finite algebraic-gate circuits with computational-basis ancillas and readout produce algebraic measurement effects~\cite{Giles2013}. The preparation gate set and ideal analyzer are thus distinct resources; synthesis accuracy, calibration, and probability-estimation costs remain separate.

\section{No uniform inverse stability over the full class} \label{sec:instability}

For any rank-one $\Pi=|v\rangle\langle v|$ in $d\ge2$, choose a normalized $|w\rangle\perp|v\rangle$ and set $|\psi_\pm\rangle=(|v\rangle\pm|w\rangle)/\sqrt2$. These orthogonal states both yield probability $1/2$ but need not be algebraic. Approximating each by normalized Gaussian-rational vectors gives algebraic pure-state sequences $\rho_q^+$ and $\rho_q^-$. Then \begin{equation} D(\rho_q^+,\rho_q^-)\longrightarrow1, \qquad |\Tr[\Pi(\rho_q^+-\rho_q^-)]|\longrightarrow0, \label{eq:unstable-inverse} \end{equation} where $D(\rho,\sigma)=\tfrac12\|\rho-\sigma\|_1$. For the universal projector, distinct states still have unequal probabilities, but the difference can be arbitrarily small. Hence no uniform inverse modulus tending to zero can bound trace distance by probability difference over the entire algebraic class.

For $M$ independent binary trials, a coupling gives \begin{equation} \operatorname{TV}\bigl(\mathrm{Bern}(p)^{\otimes M}, \mathrm{Bern}(q)^{\otimes M}\bigr)\le M|p-q|. \label{eq:finite-record-distance} \end{equation} For any fixed finite $M$, almost orthogonal algebraic states can therefore have arbitrarily close record distributions. The construction establishes exact injectivity but does not provide an efficient universal inversion algorithm.

\section{Finite-set tolerance} \label{sec:finite}

For a finite set of distinct algebraic centers $\mathcal C=\{\rho_i^{(0)}\}_{i=1}^N$, $N\ge2$, put $p_i^{(0)}=\Tr(\Pi\rho_i^{(0)})$ and $\Delta_{\mathcal C}=\min_{i\ne j}|p_i^{(0)}-p_j^{(0)}|$. The universal projector gives $\Delta_{\mathcal C}>0$. Suppose that the prepared state, actual measurement effect, and probability estimate satisfy \begin{equation} D(\rho,\rho_i^{(0)})\le\eta, \quad \|E-\Pi\|_\infty\le\kappa, \quad |\widehat p-\Tr(E\rho)|\le\epsilon_{\mathrm{est}}, \label{eq:error-assumptions} \end{equation} with $0\le E\le I$. The effect inequality for trace distance and the operator-norm bound give \begin{align} |\widehat p-p_i^{(0)}| &\le \epsilon_{\mathrm{est}}+|\Tr[(E-\Pi)\rho]| +|\Tr[\Pi(\rho-\rho_i^{(0)})]|\label{eq:error-decomposition}\\ &\le \epsilon_{\mathrm{est}}+\kappa+\eta. \label{eq:finite-error-bound} \end{align} Thus nearest-nominal-probability decoding succeeds if $2(\eta+\kappa+\epsilon_{\mathrm{est}})<\Delta_{\mathcal C}$. The actual state need not be algebraic: the task is to identify its nominal label, not recover its continuous deviation from the center. The projector itself can be chosen independently of $\mathcal C$, whereas evaluating $\Delta_{\mathcal C}$ and performing nearest-probability decoding require specifying the candidate dictionary.

A fixed computational-basis input on a fixed register, with a bounded number of gates drawn from a finite algebraic gate set, gives a finite output dictionary. A bounded $T$-count also suffices for unitary Clifford+$T$ circuits on a fixed initialized register, including any ancillas: arbitrary Clifford blocks can be reduced to elements of the finite Clifford group modulo global phase, leaving finitely many choices of blocks and $T$-gate positions. This observation supplies finite dictionaries without assuming a quantitative bound on their probability spacing.

For a known finite alphabet, the projector can be reoptimized without requiring algebraic centers or injectivity outside that alphabet. The four- and six-state alphabets are algebraic, but their optimized analyzers do not implement the universal projector. For example, the four-state optimal axis has zero $y$ component, so both circular polarization states yield $1/2$ and remain indistinguishable under that analyzer.

\section{Tight intervals for a fidelity constraint} \label{sec:intervals}

We use squared Uhlmann fidelity, which for a pure target is $F_i=\langle\psi_i|\rho|\psi_i\rangle$. Write $\rho=(I+\mathbf s\cdot\boldsymbol\sigma)/2$, $|\mathbf s|\le1$, and let $\mathbf r_i$ be the target unit Bloch vector. Set $c_i=\mathbf n\cdot\mathbf r_i$ and decompose \begin{equation} \mathbf n=c_i\mathbf r_i+\sqrt{1-c_i^2}\,\mathbf u_i, \qquad \mathbf s=t\mathbf r_i+\mathbf s_\perp. \label{eq:bloch-decomposition} \end{equation} Here $\mathbf u_i$ is a unit vector orthogonal to $\mathbf r_i$, and $\mathbf s_\perp\cdot\mathbf r_i=0$. At fixed $F_i=f$, $t=2f-1$ and $|\mathbf s_\perp|\le\sqrt{1-t^2}$. The exact-fidelity slice has extrema \begin{equation} B_i^\pm(f)=\frac12+c_i(f-\tfrac12) \pm\sqrt{1-c_i^2}\sqrt{f(1-f)}. \label{eq:fixed-fidelity-bounds} \end{equation} The pure vectors \begin{equation} \mathbf s_i^\pm(f)=(2f-1)\mathbf r_i \pm2\sqrt{f(1-f)}\,\mathbf u_i \label{eq:extremal-pure-states} \end{equation} attain these extrema; mixed states cannot have a larger transverse radius. The endpoint cases $c_i=\pm1$ follow by continuity.

Under the lower-bound constraint $F_i\ge F_0$, the optimization also ranges over $t\in[2F_0-1,1]$. If the $+\mathbf n$ eigenstate is allowed, the upper endpoint is $1$; if the $-\mathbf n$ eigenstate is allowed, the lower endpoint is $0$. Otherwise, the extrema lie on $t=2F_0-1$. With $p_i^{(0)}=(1+c_i)/2$, \begin{equation} L_i(F_0)= \begin{cases} 0,&F_0\le1-p_i^{(0)},\\ B_i^-(F_0),&F_0>1-p_i^{(0)}, \end{cases} \qquad U_i(F_0)= \begin{cases} 1,&F_0\le p_i^{(0)},\\ B_i^+(F_0),&F_0>p_i^{(0)}. \end{cases} \label{eq:cumulative-fidelity-bounds} \end{equation} These are $p_i^-(F_0)$ and $p_i^+(F_0)$ in the clipped angular formula of main-text Eq.~(6). Pure states attain every endpoint, and convexity fills each interval. These single-target bounds specialize the projector fidelity--expectation intervals of Weber \emph{et al.}~\cite{Weber2022} to a pure qubit target; here we optimize one common analyzer across the entire alphabet.

The fixed-$f$ bands in main-text Fig.~4 differ from the lower-bound neighborhoods in Fig.~2; their relevant endpoints coincide only before saturation. If the preparation model is imperfect, the setting fidelity $F_{\mathrm{set}}$ need not equal the actual fidelity.

\section{Angular criterion: necessity and sufficiency} \label{sec:criterion}

Let $\alpha_i=\arccos(\mathbf n\cdot\mathbf r_i)$ and $\gamma_0=2\arccos\sqrt{F_0}$. Each probability interval is the monotone image under $p(\beta)=\cos^2(\beta/2)$ of \begin{equation} J_i=[\max(0,\alpha_i-\gamma_0),\min(\pi,\alpha_i+\gamma_0)]. \label{eq:angular-interval} \end{equation} For ordered distinct centers $\alpha_i<\alpha_{i+1}$, the intervals are disjoint if and only if $\alpha_{i+1}-\alpha_i>2\gamma_0$. Endpoint clipping cannot create overlap when this inequality holds. Otherwise, the midpoint $(\alpha_i+\alpha_{i+1})/2$ lies in both intervals, even after clipping. Thus, for $N\ge2$, \begin{equation} \mathcal I_i(F_0)\cap\mathcal I_j(F_0)=\varnothing\quad(i\ne j) \quad\Longleftrightarrow\quad F_0>\cos^2\!\left(\frac{\Delta_\alpha(\mathbf n)}4\right). \label{eq:critical-fidelity} \end{equation} At equality, at least one pair touches, making the contact probability ambiguous. If two nominal probabilities coincide, $\Delta_\alpha=0$, and no allowed $F_0\le1$ separates all labels.

\section{Global optima for the four- and six-state alphabets} \label{sec:optima}

Use $H/V\leftrightarrow\pm z$, $D/A\leftrightarrow\pm x$, and $R/L\leftrightarrow\pm y$, with the phases defined in main-text Eq.~(8). Independent axis-sign changes, alphabet-preserving permutations, and complementary outputs give equivalent optimal designs.

\subsection*{Four states}

By symmetry, take $n_x\ge n_z\ge0$ and set $a=\arccos n_x$, $b=\arccos n_z$. The ordered polar angles are $a,b,\pi-b,\pi-a$. A minimum gap of at least $m$ requires \begin{equation} a\le\frac{\pi-3m}{2}, \qquad b\le\frac{\pi-m}{2}, \qquad0\le m\le\frac\pi3. \label{eq:four-angular-bounds} \end{equation} Using $n_x^2+n_z^2\le1$ gives \begin{equation} 1\ge\cos^2a+\cos^2b \ge\sin^2\frac{3m}{2}+\sin^2\frac m2. \label{eq:four-normalization-bound} \end{equation} The final expression increases strictly on $[0,\pi/3]$: both sine arguments lie in $[0,\pi/2]$, and their squared sum is nonconstant on every subinterval. It equals one at $m=\pi/4$. The bound $m\le\pi/4$ is attained by \begin{equation} \mathbf n_4^+=(\cos(\pi/8),0,\sin(\pi/8)), \qquad F_{\mathrm{crit}}^{(4)}=\cos^2(\pi/16)=0.9619397663\ldots. \label{eq:four-optimum} \end{equation} The analyzer uses the H-port convention $\mathbf n_4=-\mathbf n_4^+$.

\subsection*{Six states}

Assume $n_x\ge n_y\ge n_z\ge0$ and let $a,b,c$ be their inverse cosines. The ordered angles are $a,b,c,\pi-c,\pi-b,\pi-a$. A minimum gap of at least $m$ requires \begin{equation} a\le\frac{\pi-5m}{2}, \quad b\le\frac{\pi-3m}{2}, \quad c\le\frac{\pi-m}{2}, \quad0\le m\le\frac\pi5. \label{eq:six-angular-bounds} \end{equation} Since the three squared components sum to one, \begin{equation} 1\ge\sin^2\frac{5m}{2}+\sin^2\frac{3m}{2}+\sin^2\frac m2. \label{eq:six-normalization-bound} \end{equation} Each sine argument lies in $[0,\pi/2]$ for $0\le m\le\pi/5$, so the right-hand side increases strictly from zero to more than one. The unique point $m_*$ at which it equals one gives an upper bound, attained by \begin{equation} \mathbf n_6^+=(\sin(5m_*/2),\sin(3m_*/2),\sin(m_*/2)), \qquad \cos m_*+\cos3m_*+\cos5m_*=1. \label{eq:six-optimum} \end{equation} Numerically, \begin{align} m_*&=0.3829361097636204\ \mathrm{rad}=21.9406229\ldots^\circ, \label{eq:six-gap}\\ \mathbf n_6^+&\simeq(0.8176633,0.5433347,0.1903003), \label{eq:six-axis-numeric}\\ F_{\mathrm{crit}}^{(6)}&=\cos^2(m_*/4)=0.9908629609\ldots. \label{eq:six-critical-numeric} \end{align} The H-port convention is $\mathbf n_6=-\mathbf n_6^+$. The corresponding nominal probabilities are \begin{center} \begin{tabular}{lrrrrrr} \toprule

& $H$ & $V$ & $D$ & $A$ & $R$ & $L$\\ \midrule Four-state analyzer & 0.308658 & 0.691342 & 0.038060 & 0.961940 & --- & ---\\ Six-state analyzer & 0.404850 & 0.595150 & 0.091168 & 0.908832 & 0.228333 & 0.771667\\ \bottomrule \end{tabular} \end{center}

For comparison with the explicit universal construction, setting $d=2$ in Eq.~\eqref{eq:universal-projector} directly in the $\{|H\rangle,|V\rangle\}$ basis gives the Bloch vector \[ \mathbf n_{\mathrm{univ}} =\left(\frac{\cos(1/2)}{\cosh(1/2)},\frac{\sin(1/2)}{\cosh(1/2)},-\tanh(1/2)\right) \simeq(0.778257,0.425164,-0.462117). \] Its minimum angular separations are $\Delta_\alpha\simeq0.411504\ \mathrm{rad}$ ($F_{\mathrm{crit}}\simeq0.989454$) on $\mathcal C_4$ and $\Delta_\alpha\simeq0.041238\ \mathrm{rad}$ ($F_{\mathrm{crit}}\simeq0.999894$) on $\mathcal C_6$. Relative to this specific projector, the optimized axes in Eqs.~\eqref{eq:four-optimum} and \eqref{eq:six-optimum} increase the tolerable preparation infidelity $1-F_{\mathrm{crit}}$ by factors of approximately $3.61$ and $86.0$, respectively. These optimizations minimize the required preparation fidelity for a single fixed projective readout with exact probabilities.

\section{Readout uncertainty, sampled gaps, and conditional monitoring} \label{sec:readout}

Order candidates by increasing nominal probability and put \begin{equation} g(F_0)=\min_i[L_{i+1}(F_0)-U_i(F_0)]. \label{eq:robust-gap} \end{equation} If $|\widehat p-p|\le\epsilon_p$, each interval expands by $\epsilon_p$ at both ends, with physical clipping if needed. The expanded intervals are pairwise disjoint when $g(F_0)>2\epsilon_p$, and the gap-midpoint threshold \begin{equation} t_i(F_0)=\tfrac12[U_i(F_0)+L_{i+1}(F_0)] \label{eq:midpoint-threshold} \end{equation} is a valid decision boundary. At $g=2\epsilon_p$, intervals can touch, so a uniform guarantee requires strict inequality.

For the optimal designs with equally spaced polar angles in Sec.~\ref{sec:optima}, the fidelity-independent contact boundaries in main-text Fig.~4 provide an alternative. With candidates ordered by increasing nominal probability (and hence decreasing $\alpha_i$), adjacent intervals meet at the angular midpoint when $F_0=F_{\mathrm{crit}}$. The contact probability is \begin{equation} \tau_i=\cos^2\!\left(\frac{\alpha_i+\alpha_{i+1}}4\right). \label{eq:contact-boundary} \end{equation} For every $F_0>F_{\mathrm{crit}}$, $U_i(F_0)<\tau_i<L_{i+1}(F_0)$, so these fixed boundaries identify all allowed labels with exact readout. They need not coincide with the gap midpoints $t_i(F_0)$ at a given $F_0$. Their bounded-readout-error condition is \begin{equation} \epsilon_p<b_\tau(F_0), \qquad b_\tau(F_0)=\min_i\{\tau_i-U_i(F_0),\ L_{i+1}(F_0)-\tau_i\}. \label{eq:contact-margin} \end{equation} By contrast, $g(F_0)>2\epsilon_p$ guarantees the gap-midpoint rule, not an arbitrary set of fixed boundaries. The reported sampled-range statistics are independent of both decision rules.

For adjacent angles separated by $m$ before clipping, the signed probability gap is \begin{equation} g_i=\sin\!\left(\frac{\alpha_i+\alpha_{i+1}}2\right) \sin(m/2-\gamma_0). \label{eq:signed-gap} \end{equation} The minimum must be taken over signed gaps; a prefactor valid for positive gaps cannot be reused after the sign changes. Above the optimal threshold, the outer pairs give the minimum for the symmetric designs. Below it, the central pair can give the most negative gap. For four states at $F_0=0.960$, the minimum is about $-0.010017$, not the outer-pair gap.

A range sampled at finitely many settings need not reach the extrema of the full fidelity neighborhood. Without readout noise, its gap can overestimate the worst-case gap; noise can change it in either direction. Neither the mean absolute deviation nor the sample range alone provides a worst-case uncertainty bound or a confidence-qualified classification rate.

Interval membership does not certify the fidelity promise. If $U$ commutes with $P_{\mathbf n}$, then \begin{equation} \Tr(P_{\mathbf n}U\rho U^\dagger)=\Tr(P_{\mathbf n}\rho), \label{eq:blind-rotations} \end{equation} even though $U\rho U^\dagger$ can differ from $\rho$. A one-probability monitor therefore has blind directions. For a known label, a probability estimate outside the error-expanded interval contradicts the combined state and readout assumptions; agreement alone neither establishes fidelity nor detects all drift. The probability must be obtained from repeated preparations of the same label or label-conditioned records. Both equally weighted ideal alphabets average to $I/2$, giving an unconditioned probability of $1/2$ for every rank-one projector.

\section{Polarization implementation} \label{sec:experiment}

Horizontally polarized light from a 1550-nm continuous-wave laser passes through an HWP--QWP pair for state preparation. A QWP--HWP--PBS analyzer maps the selected projection to the transmitted H port, where the power is measured. The analyzer remains fixed within each alphabet's data set. We use the polarization convention of main-text Eq.~(8): $D/A=(H\pm V)/\sqrt2$ and $R/L=(H\pm iV)/\sqrt2$.

Let $J=\langle\mathbf E\mathbf E^\dagger\rangle$ be the polarization coherence matrix, with $\mathbf E=(E_H,E_V)^{\mathsf T}$. Its normalized form and the ideal lossless H-port power obey \begin{equation} \rho_{\mathrm{pol}}=\frac{J}{\Tr J}, \qquad W_H=W_{\mathrm{in}}\Tr(P_{\mathrm a}\rho_{\mathrm{pol}}), \label{eq:polarization-coherence} \end{equation} where $W_{\mathrm{in}}$ is the incident power and $P_{\mathrm a}$ is the analyzer projection. Thus the normalized polarization readout follows the qubit projection rule.

For the ideal wave-plate model, define \begin{align} R(\theta)&=\begin{pmatrix} \cos\theta&-\sin\theta\\ \sin\theta&\cos\theta \end{pmatrix},\label{eq:jones-rotation}\\ H(\theta)&=R(\theta)\begin{pmatrix}1&0\\0&-1\end{pmatrix}R(-\theta), \qquad Q(\theta)=R(\theta)\begin{pmatrix}1&0\\0&i\end{pmatrix}R(-\theta). \label{eq:waveplates} \end{align} Angles are measured from the H axis. For preparation angles $h_{\mathrm p},q_{\mathrm p}$ and analyzer angles $q_{\mathrm a},h_{\mathrm a}$, \begin{equation} |\psi_{\mathrm{set}}\rangle=Q(q_{\mathrm p})H(h_{\mathrm p})|H\rangle, \qquad U_{\mathrm a}=H(h_{\mathrm a})Q(q_{\mathrm a}), \qquad P_{\mathrm a}=U_{\mathrm a}^\dagger|H\rangle\langle H|U_{\mathrm a}. \label{eq:preparation-analyzer} \end{equation} The nominal analyzer angles are \begin{center} \begin{tabular}{lrr} \toprule Alphabet & QWP (degrees) & HWP (degrees)\\ \midrule Four states & 33.750000 & 61.875000\\ Six states & 38.449198 & 55.996866\\ \bottomrule \end{tabular} \end{center} These angles realize the negative-axis optima $\mathbf n_4$ and $\mathbf n_6$ of Sec.~\ref{sec:optima} to the displayed precision. They specify the ideal model, not an independently measured alignment accuracy.

For each setting, the model fidelity and projection probability are \begin{equation} F_{\mathrm{set}}=|\langle\psi_i|\psi_{\mathrm{set}}\rangle|^2, \qquad p=\langle\psi_{\mathrm{set}}|P_{\mathrm a}|\psi_{\mathrm{set}}\rangle. \label{eq:model-predictions} \end{equation} The four-state scan has 31 settings per target, from $F_{\mathrm{set}}=1$ to $0.970$ in steps of $0.001$, for 124 settings in total. The six-state scan has 13 settings per target, from $1$ to $0.994$ in steps of $0.0005$, for 78 settings. For every nonnominal setting ($F_{\mathrm{set}}<1$), one azimuthal deviation direction was sampled uniformly on the corresponding constant-fidelity circle and realized by setting wave-plate angles $(h_{\mathrm p},q_{\mathrm p})$ matching that grid value of $F_{\mathrm{set}}$. The points are distinct preparation settings, not repeat measurements of the same state. The displayed $F_{\mathrm{set}}$ values are model predictions, not independently measured tomographic fidelities.

We normalize the H-port power at each preparation setting $s$ by a common full-scale H-port reference: \begin{equation} \widehat p_s=\frac{W_s}{W_{\mathrm{ref}}}, \label{eq:powernorm} \end{equation} where $W_s$ is the measured H-port power and $W_{\mathrm{ref}}$ is recorded under full-transmission alignment, by aligning a prepared polarization state with the analyzer projection. Both alphabets use the same reference, without an additional fitted scale or offset. Interpreting the ratio as a probability requires the correct full-scale H-port response and control or correction of power, transmission, detector response, and background. The present data provide no calibration-error bound; reference errors produce a shared scale error. Recorded values outside the ideal fixed-$F_{\mathrm{set}}$ envelopes reflect combined departures from the ideal preparation, analyzer, and normalization model, which are not separately bounded here.

\section{Experimental summary statistics} \label{sec:dataprocess}

Across all $N_{\mathrm{set}}$ preparation settings of an alphabet, the mean absolute deviation compares normalized power $\widehat p_s$ with theoretical probability $p_s$ at the same preparation setting: \begin{equation} \mathrm{MAE}=\frac{1}{N_{\mathrm{set}}}\sum_{s=1}^{N_{\mathrm{set}}}|\widehat p_s-p_s|. \label{eq:mean-absolute-deviation} \end{equation} For target label $i$, define the sampled range \begin{equation} \widehat L_i=\min_{s:\,i(s)=i}\widehat p_s, \qquad \widehat U_i=\max_{s:\,i(s)=i}\widehat p_s. \label{eq:sampled-ranges} \end{equation} For labels ordered by increasing nominal probability, the minimum separation between sampled ranges is \begin{equation} g_{\mathrm{sample}}=\min_i(\widehat L_{i+1}-\widehat U_i). \label{eq:sampled-gap} \end{equation} Using all $N_{\mathrm{set}}=124$ four-state and $N_{\mathrm{set}}=78$ six-state settings, including the nominal target settings, gives \begin{center} \begin{tabular}{lrr} \toprule Quantity & Four states & Six states\\ \midrule Mean absolute deviation & $9.3368\times10^{-3}$ & $8.5840\times10^{-3}$\\ Minimum sampled separation & $0.0352048$ & $0.0255407$\\ \bottomrule \end{tabular} \end{center} The smallest sampled gaps lie between $D$ and $H$ for four states, and between $D$ and $R$ for six states. In addition, all $124$ four-state and $78$ six-state normalized-power readouts fall on the correct sides of the model-derived contact boundaries $\tau_i$ of Sec.~\ref{sec:readout}, which are determined by the model rather than fitted to the measured ranges. These statistics describe the tested settings, not a worst-case guarantee over the full fidelity neighborhoods.


%